\documentclass[%
 aip,
 amsmath,amssymb,
 reprint,%
]{revtex4-1}
\usepackage{graphicx}

\usepackage{dcolumn}
\usepackage{bm}

\usepackage[utf8]{inputenc}
\usepackage[T1]{fontenc}
\usepackage{mathptmx}
\usepackage{etoolbox}
\usepackage{color,amssymb,amsmath} 
\usepackage{gensymb} 
\usepackage{siunitx}
\usepackage{wasysym}

\makeatletter
\def\@email#1#2{%
 \endgroup
 \patchcmd{\titleblock@produce}
  {\frontmatter@RRAPformat}
  {\frontmatter@RRAPformat{\produce@RRAP{*#1\href{mailto:#2}{#2}}}\frontmatter@RRAPformat}
  {}{}
}%
\makeatother
\begin{document}


\title{Fabrication and performance limits of dc nanoSQUID-on-tip sensors}
\author{C. Zhang}\thanks{These authors contributed equally.}%

\author{E. Redekop}\thanks{These authors contributed equally.}

\author{C. L. Tschirhart}%

\author{O. I. Sheekey}%

\author{T. B. Arp}%

\author{B. A. Foutty}

\author{R. Zhang}

\author{W. Zhou}

\author{G. Babikyan}

\author{D. Gong}

\author{A. Keough}

\affiliation{%
Department of Physics, University of California, Santa Barbara, California 93106, USA
}%

\author{M. E. Huber}
\affiliation{Departments of Physics and Electrical Engineering, University of Colorado, Denver, Colorado 80204, USA
}

\author{A. F. Young\textsuperscript{*}}\email{andrea@physics.ucsb.edu}
\affiliation{%
Department of Physics, University of California, Santa Barbara, California 93106, USA
}%


\begin{abstract}
\noindent\textbf{Abstract}\par\smallskip\noindent
nanoSQUID-on-tip (nSOT) sensors fabricated on the apex of pulled quartz pipettes are excellent tools for low-temperature scanning magnetometry, combining nanoscale spatial resolution with high magnetic sensitivity. 
We report an optimized fabrication procedure for indium nSOT sensors along with structural and electrical characterization of the resulting devices. 
Our cryogenically cooled evaporation yields a polycrystalline film with nanoscale grain structure. 
Above the $1/f$ noise knee of \qty{2}{kHz}, our sensors show flux sensitivity as good as \qty{25}{n\Phi_0.Hz^{-1/2}}, corresponding to magnetic field noise of a few \unit{nT.Hz^{-1/2}} for \qty{150}{nm} diameter tips. 
Notably, we find a flux noise of 500--\qty{600}{n\Phi_0.Hz^{-1/2}} at \qty{1}{Hz}, several times better than in literature studies of planar SQUIDs. 
Time-domain measurements reveal that the regime of negative differential conductance results from self-heating rather than the intrinsic nonlinearity of junctions, leading to dramatically reduced measurement bandwidth. 
Our results motivate further improvements in nSOT magnetometry with lower on-tip dissipation. 

\end{abstract}

\maketitle

The development of low-dimensional material systems with unique magnetic, spintronic, and/or transport properties has spurred great interest in local magnetometry that combines sensitivity and spatial resolution. 
nanoSQUID-on-tip (nSOT) sensors are superconducting quantum interference devices~\cite{clarke_squid_2004,clarke_squid_2006} fabricated on the sharp, nanoscale apex of a pulled quartz pipette~\cite{finkler_self-aligned_2010}, and are uniquely suited for magnetic imaging at cryogenic temperatures. 
Recent improvements in nSOT design include optimizing the superconducting material for different temperatures and magnetic fields~\cite{vasyukov_scanning_2013,bagani_sputtered_2019,anahory_squid--tip_2020,romagnoli_fabrication_2023} as well as engineering on-tip circuitry for stable SQUID performance~\cite{anahory_squid--tip_2020} and/or additional tunability~\cite{uri_electrically_2016}. 
These sensors have been deployed successfully to image a variety of phenomena, most notably in van der Waals heterostructures~\cite{halbertal_nanoscale_2016,halbertal_imaging_2017,marguerite_imaging_2019,uri_nanoscale_2020,uri_mapping_2020,aharon-steinberg_long-range_2021,tschirhart_imaging_2021,grover_chern_2022,zhou_imaging_2023,tschirhart_intrinsic_2023,bocarsly_de_2024,redekop_direct_2024,arp_intervalley_2024,auerbach_isospin_2025,patterson_superconductivity_2025,zhang_imaging_2026,zhang_imaging_meissner_2026}. 
However, understanding of nSOT performance remains incomplete, with resistively and capacitively shunted junction (RCSJ)-based electrical models failing to fully capture the experimental phenomenology, and the origin of the observed flux noise not well understood. 

\begin{figure}[hb!]
    \centering
    \vspace{-.25in}
    \includegraphics[width=.5\textwidth]{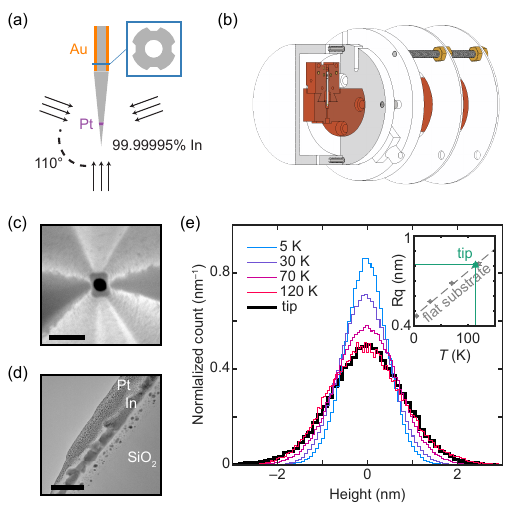}
    \vspace{-.25in}
    \caption{\textbf{nSOT fabrication and film characterization.}
    (a) Schematic view of three-step deposition sequence on a quartz pipette. Inset shows the pipette cross section (outer diameter $=\qty{1}{mm}$).
    (b) Setup for cryogenically cooled evaporation, showing the tip assembly thermally anchored to a flow helium cryostat, an Al cap, and baffles in series. 
    (c) SEM image of a completed In nSOT sensor acquired at a beam current of \qty{0.2}{nA} and an accelerating voltage of \qty{10}{kV}. 
    (d) TEM image of a tip cross section, showing the quartz (SiO$_2$) substrate, the polycrystalline In film, and a sacrificial Pt coating layer. Scale bars: \qty{300}{nm}. 
    (e) Histograms for AFM topographs of In films deposited on the tip and on flat quartz substrates at varying temperatures as marked. Inset shows the root-mean-square roughness, Rq, as a function of temperature and a linear fit, from which we estimate an effective tip temperature of \qty{114}{K} during deposition. 
    }
    \label{fig:fig1}
\end{figure}

\begin{figure*}[ht!]
    \centering
    \includegraphics[width=\textwidth]{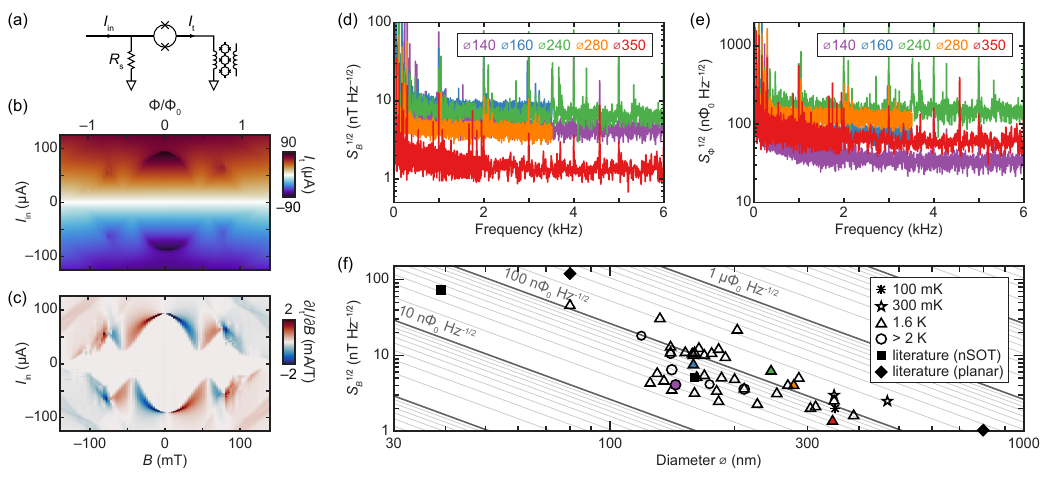}
    \vspace{-.25in}
    \caption{\textbf{Characterizing magnetic sensitivity.}
    (a) nSOT readout scheme. The circuitry is thermally anchored at LHe temperatures and the SSAA is magnetically shielded with a 
    \textmu-metal enclosure. 
    (b) The readout current $I_\mathrm{t}$ as a function of applied field $B$ and input bias current $I_\mathrm{in}$ for a $\diameter=\qty{160}{nm}$ In nSOT operating at $T=\qty{2.6}{K}$. $\Phi_0=h/2e$ is the superconducting flux quantum. 
    (c) Differential transfer function $(\partial I_\mathrm{t}/\partial B)_{I_\mathrm{in}}$ extracted from panel b. 
    (d) Magnetic field sensitivity as a function of frequency for several In nSOTs as labeled, obtained from the measured SSAA output noise and calibrated transfer function. 
    (e) The corresponding flux sensitivity as a function of frequency. 
    (f) Magnetic field sensitivity at the white noise floor for multiple In nSOTs of various diameters, overlaid on isograms of flux sensitivity as marked. nSOTs presented in panels d and e are color-coded. All data are extracted at $f\approx\qty{1.5}{kHz}$, either from the audio analyzer-measured noise spectra, or at the single frequency via a lock-in amplifier. Sensitivities from prior literature of nSOT~\cite{vasyukov_scanning_2013,anahory_squid--tip_2020} and planar nanoSQUID~\cite{nagel_superconducting_2011,weber_advanced_2025} are provided for comparison. 
    }
    \label{fig:fig2}
\end{figure*}

Here we describe an optimized fabrication process for indium (In) nSOTs and report performance of $\sim50$ sensors over a broad frequency range. 
Our nSOT fabrication follows established protocols~\cite{finkler_self-aligned_2010,vasyukov_scanning_2013,anahory_squid--tip_2020} of three-step, self-aligned deposition of a superconducting film on the apex of a pulled quartz pipette (Fig.~\ref{fig:fig1}(a)). 
The pipette is notched with four symmetric, longitudinal grooves that serve as shadow masks during deposition. 
After pulling, \qty{10}{nm} chromium (Cr)/\qty{50}{nm} gold (Au) side contact pads are deposited via electron beam evaporation, as well as an on-tip shunt film of \qty{10}{nm} Cr/\qty{15}{nm} platinum (Pt) designed to protect the nSOT from electrostatic discharge and suppress the hysteresis of the Josephson critical transition~\cite{anahory_squid--tip_2020}. 
Pt is chosen for forming appropriate Ohmic contacts with In, resulting in a consistent nSOT resistance of $R_\mathrm{n}\approx2$--\qty{4}{\ohm} in the voltage state; we note that a Au shunt is comparatively unsuitable for an In nSOT as it effectively shorts the junctions due to extensive alloying of a clean gold surface with high-purity In. 
Afterwards, the tip is ashed in an oxygen (O$_2$) plasma (\qty{0.3}{mTorr} and \qty{50}{W} for a duration of \qty{30}{s}) to improve wetting and remove surface contamination, which increases the cumulative fabrication yield. 

We perform thermal deposition of In (purity $>\qty{99.99995}{\percent}$) in a home-built high vacuum chamber, with the pipette in thermal contact with a Lakeshore ST500 liquid helium (LHe) flow cryostat. 
Cryogenic deposition is known to enable the formation of a continuous, smooth film given the tendency of indium atoms for surface thermal diffusion~\cite{anahory_squid--tip_2020}; we have thus taken care to maintain the apex temperature as low as possible. 
Our apparatus includes a large radiation shield thermally anchored to a liquid nitrogen (LN$_2$) bath, a smaller aluminum (Al) cap that further blocks radiation while providing line-of-sight paths to the deposition source, and multiple baffles surrounding the tip assembly (Fig.~\ref{fig:fig1}(b)). 
Rarefied He gas ($p=\qty{5e-3}{mbar}$) is admitted between deposition steps to improve thermal contact of the quartz pipette with the cryocooler; this results in an apex temperature as low as 5--\qty{6}{K}, evidenced by \textit{in situ} observation of the superconducting transition of lead (Pb) films with $T_\mathrm{c} = \qty{7.2}{K}$. 
To further improve the film quality, we use a comparatively low deposition rate of 0.5--\qty{1}{\angstrom/s} and control the deposition sequence via a home-built PID system: the source voltage is ramped over \qty{50}{s} to the operating point and held constant for an additional \qty{40}{s} to ensure uniform melting before a shutter to the tip is opened. 
Finally, following the deposition, the tip is warmed slowly to room temperature to avoid irreversible structural modifications of the resulting film~\cite{belevtsev_interrelation_1981}; the complete warm-up takes approximately \qty{8}{h}. 

\begin{figure*}[ht!]
    \centering
    \includegraphics[width=\textwidth]{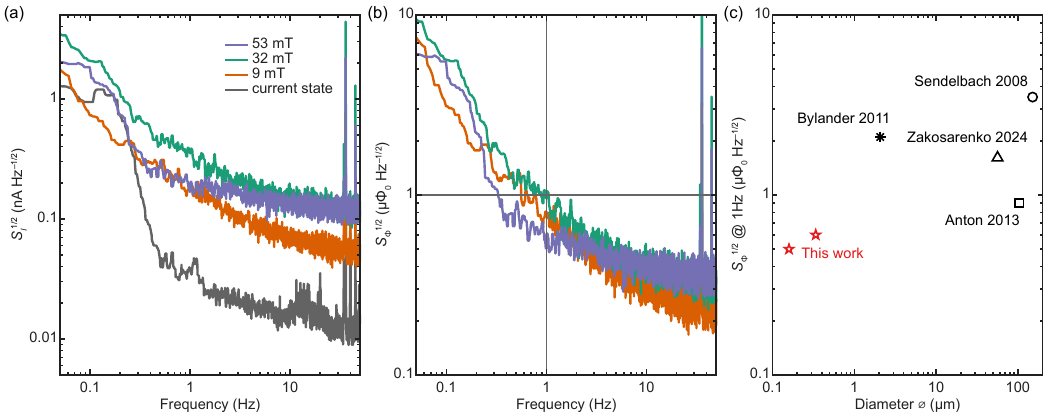}
    \vspace{-.25in}
    \caption{\textbf{Low-frequency noise of nSOT.}
    (a) SSAA ouput noise amplitude spectra for a $\diameter=\qty{340}{nm}$ In nSOT at different working points as labeled, including in the current state where the magnetic sensitivity vanishes. 
    (b) The corresponding flux noise amplitude spectra. 
    (c) Flux noise at \qty{1}{Hz} for In nSOT sensors ($\diameter=\qty{160}{nm}$ and $\diameter=\qty{340}{nm}$) compared to that for planar dc SQUIDs in the literature~\cite{sendelbach_magnetism_2008,bylander_noise_2011,anton_magnetic_2013,zakosarenko_design_2024}. 
    }
    \label{fig:fig3}
\end{figure*}

Successful deposition of In results in continuous films extending to the tip apex and forming two narrow, Dayem-bridge-type Josephson junctions, as shown in a representative scanning electron microscopy (SEM) image (Fig.~\ref{fig:fig1}(c)). 
The polycrystalline structure of In film is confirmed via transmission electron microscopy (TEM) which shows crystalline domains on the \qty{50}{nm} scale (Fig.~\ref{fig:fig1}(d)). 
The film quality is further quantified via atomic force microscopy (AFM) performed at $\sim\qty{1}{mm}$ from the apex, which finds a root-mean-square roughness of \qty{810}{pm} over a \qty{1}{\um^2} area. 
This roughness can be calibrated to test depositions performed on a \emph{flat} quartz chip that is well thermalized to the cryostat. 
Comparing the roughness of the tip-deposited film with chip-deposited films at different temperatures, we infer an effective tip temperature of \qty{114}{K} during the deposition (Fig.~\ref{fig:fig1}(e)). 
This temperature is much higher than the nominal cryostat temperature of \qty{5}{K}, and is likely to originate from the poor thermal conduction of the quartz pipette in conjunction to direct and radiation heating during deposition.

To characterize the performance of the nSOT magnetometers, we use a quasi-voltage bias circuit based on a series SQUID array amplifier (SSAA) operating in a flux-locked loop~\cite{huber_dc_2001} (Fig.~\ref{fig:fig2}(a)). 
In this circuit, the nSOT is shunted by an external resistor with  $R_\mathrm{s}=3$--\qty{8}{\ohm} and the SSAA is used to read out the current passing through the tip, $I_\mathrm{t}$. 
Figure~\ref{fig:fig2}(b) shows a typical nSOT response upon sweeping the applied magnetic field and the input bias current $I_\mathrm{in}$. 
The data show an interference period of \qty{103}{mT}, corresponding to an effective SQUID loop diameter $\diameter=\qty{160}{nm}$ (comparable to the nominal loop diameter of \qty{145}{nm} determined by SEM). 
The periodic modulation persists up to $|B|\approx\qty{100}{mT}$, above which superconductivity is suppressed at the tip apex where the film is oriented perpendicular to the applied field. 
At still higher fields, the superconducting leads nearly parallel to the field transition to the normal state (not shown). 
Figure~\ref{fig:fig2}(c) shows the numerically extracted transfer function,  $(\partial I_\mathrm{t}/\partial B)_{I_\mathrm{in}}$, which is usually the largest in the voltage state immediately above the critical transition ($I_\mathrm{in}\gtrsim I_\mathrm{c}$). 
The transfer function, however, vanishes near the $I_\mathrm{c}$ extrema at $\Phi=n\Phi_0/2$. 

We parameterize the sensitivity as the flux or magnetic field amplitude spectral density, determined by dividing an audio frequency spectrum analyzer measurement of the SSAA output noise by the differential transfer function. 
Figure~\ref{fig:fig2}(d,e) show the resulting noise spectra for several nSOT sensors with $\diameter=140$--\qty{350}{nm}. 
At the white noise floor (observed above \qty{2}{kHz}) we find $S_B^{1/2}=1$--\qty{8}{nT.Hz^{-1/2}}, corresponding to flux sensitivities of $S_\Phi^{1/2}=30$--$\qty{200}{n\Phi_0.Hz^{-1/2}}$. 
Comprehensive statistics for 47 measured nSOTs are shown in Fig.~\ref{fig:fig2}(f); larger sensors show comparable flux noise, and thus lower magnetic field noise. 
Our best measured flux sensitivity, $S_\Phi^{1/2}\approx\qty{25}{n\Phi_0.Hz^{-1/2}}$, improves only marginally over the prior art~\cite{anahory_squid--tip_2020} of $S_\Phi^{1/2}\approx\qty{42}{n\Phi_0.Hz^{-1/2}}$. 
However, we note that the diameter-independent flux noise means that our larger sensors routinely show exceptional magnetic field sensitivity below \qty{5}{nT.Hz^{-1/2}}, which has not been previously reported. 

\begin{figure*}[ht!]
    \centering
    \includegraphics[width=\textwidth]{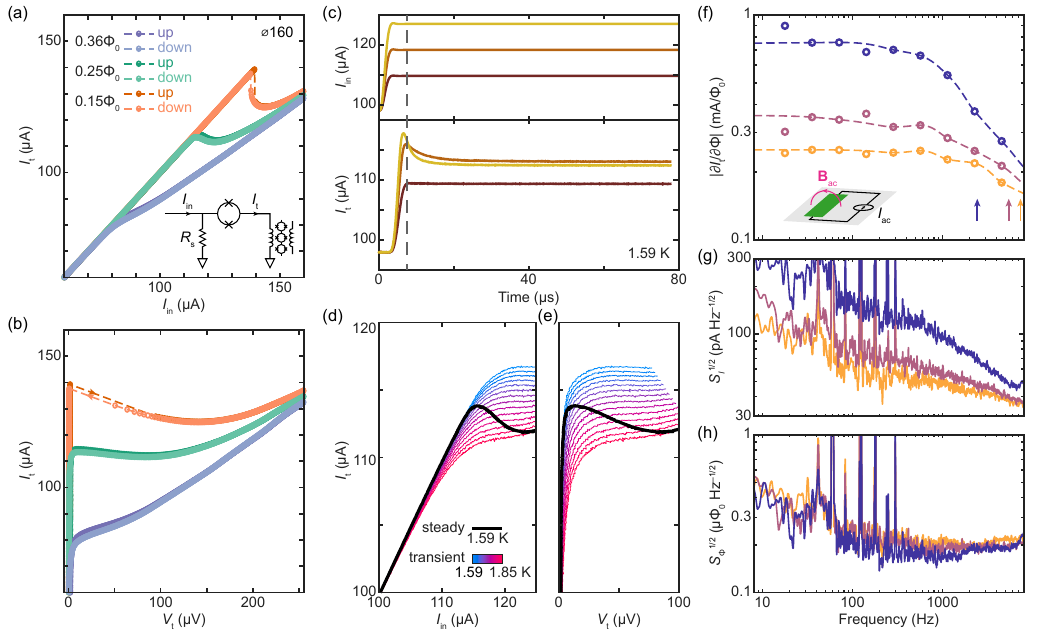}
    \vspace{-.25in}
    \caption{\textbf{Self-heating effects in nSOT response.}
    (a) $I_\mathrm{t}$ as a function of $I_\mathrm{in}$ for a $\diameter=\qty{160}{nm}$ In nSOT biased at different flux values as labeled. 
    (b) The corresponding $I_\mathrm{t}$--$V_\mathrm{t}$ curves, showing negative differential conductance for $|\Phi|\lesssim\Phi_0/4$. 
    (c) Time-domain characterization at $T=\qty{1.59}{K}$ and $\Phi=0.25\Phi_0$. $I_\mathrm{in}$ (top) is stepped from a fixed initial point in the current state to a target value; in response, $I_\mathrm{t}$ (bottom) rises to a transient state (marked by the dashed line) before relaxing to a steady-state value. 
    (d) Extracted steady-state and transient $I_\mathrm{t}$ curves as the $I_\mathrm{in}$ target is swept, at temperature(s) as marked. 
    (e) The corresponding steady-state and transient $I_\mathrm{t}$--$V_\mathrm{t}$ curves. 
    (f) Frequency-dependent transfer function for several working points in the negative $\partial I/\partial V$ regime, acquired by measuring the nSOT response to the ac fringe magnetic field, $\mathbf{B}_\mathrm{ac}$, generated by ac current flow in a nearby micron-scale wire (see inset). Arrows indicate \qty{3}{dB} cutoffs. The working points are $(I_\mathrm{t},V_\mathrm{t})=(\qty{76.8}{\uA},\qty{41}{\uV})$ (blue), (\qty{76.3}{\uA},\qty{46}{\uV}) (purple), and (\qty{75.9}{\uA},\qty{50}{\uV}) (orange). $I_\mathrm{c}\approx\qty{81}{\uA}$. 
    (g) Noise amplitude spectral density of $I_\mathrm{t}$ as a function of frequency. 
    (h) Flux noise amplitude spectral density inferred from panels f and g. 
    The data in panels a to e were taken in He exchange gas ($p=0.5$--\qty{2}{mbar}) and that in panels f to h were taken in high vacuum ($p<\qty{1e-5}{mbar}$). 
    }
    \label{fig:fig4}
\end{figure*}

We also characterize the flux noise at very low frequency where two level system noise dominates. 
This regime is relevant for true dc magnetometry and of fundamental interest as a probe of noise sources in materials~\cite{faoro_microscopic_2008}. 
Noise in this regime exhibits $1/f^\alpha$ behavior; previous work has found an apparently ``universal'' bound of 1--\qty{4}{\micro\Phi_0.Hz^{1/2}} at a frequency of \qty{1}{Hz} across a range of dc SQUID geometries~\cite{sendelbach_magnetism_2008,bylander_noise_2011,anton_magnetic_2013,zakosarenko_design_2024} as well as in phase qubits~\cite{bialczak_1/f_2007,sank_flux_2012,rower_evolution_2023}. 
Figure~\ref{fig:fig3}(a) shows the nSOT current noise spectral density measured for a $\diameter=\qty{340}{nm}$ sensor at several working points, including in the current state where the magnetic field transfer function is negligible. 
The large enhancement in noise at the magnetically sensitive points is consistent with the bulk of the noise arising from input flux noise. 
Figure~\ref{fig:fig3}(b) shows the same data plotted as input-referred flux noise.  
At \qty{1}{Hz}, this sensor exhibits $S_\Phi^{1/2}(\qty{1}{Hz})=600$--$\qty{1000}{n\Phi_0.Hz^{-1/2}}$, significantly lower than typical literature reports of planar SQUIDs. 
Figure~\ref{fig:fig3}(c) compares measurements from two of our sensors to several literature reports of \qty{1}{Hz} flux noise. 
Our data shows lower flux noise than larger, planar sensors~\cite{sendelbach_magnetism_2008,bylander_noise_2011,zakosarenko_design_2024,anton_magnetic_2013}, although the improvement is inconsistent with a simple picture~\cite{faoro_microscopic_2008} in which low frequency noise arises from uniformly distributed fluctuating spins within the SQUID loop; this is even more obvious given that our tips contain no surface hosting spins within the loop itself. 
It thus seems likely that the dominant contributors to the low frequency flux noise are indeed on the superconductor surface, and that the improvement we observe arises from the distinct nSOT geometry in which junction and loop surface area are both minimized. 

We turn finally to an analysis of the voltage-state operating regime of our sensors. 
Figure~\ref{fig:fig4}(a) shows the tip current $I_\mathrm{t}$ as a function of the applied bias current $I_\mathrm{in}$ for several different values of the magnetic flux for a $\diameter=\qty{160}{nm}$ nSOT measured at \qty{1.6}{K}. 
At $\Phi=0.36\Phi_0$, $I_\mathrm{t}$ features a single kink at a critical current of $I_\mathrm{c}\approx\qty{80}{\uA}$, repeatable under bidirectional sweeps of $I_\mathrm{in}$ (i.e., it is non-hysteretic). 
Extracting the voltage drop across the nSOT, $V_\mathrm{t}=(I_\mathrm{in}-I_\mathrm{t})R_\mathrm{s}$, we obtain an $I_\mathrm{t}$--$V_\mathrm{t}$ curve (Fig.~\ref{fig:fig4}(b)) with a continuous transition from a dissipationless current state ($I_\mathrm{t}\leq I_\mathrm{c},V_\mathrm{t}\approx0$) to a dissipative voltage state ($I_\mathrm{t}>I_\mathrm{c},V_\mathrm{t}>0$). 
At $\Phi=0.25\Phi_0$, where the critical current $I_\mathrm{c}\approx\qty{115}{\uA}$ is higher, the $I_\mathrm{t}$--$V_\mathrm{t}$ curve remains non-hysteretic but now features a regime of negative differential conductance, $\partial I_\mathrm{t}/\partial V_\mathrm{t}<0$, immediately above the transition. 
At $\Phi=0.15\Phi_0$, the transition turns weakly hysteretic and features sudden jumps in both upward and downward sweep branches. 
Notably, here $\partial I_\mathrm{t}/\partial V_\mathrm{t}$ becomes more negative, even approaching $-1/R_\mathrm{s}$, beyond which the working point is unstable. 

This commonly observed behavior~\cite{vasyukov_scanning_2013,anahory_squid--tip_2020} has historically been analyzed in terms of a quasi-voltage-biased RCSJ model, where the Stewart--McCumber parameter, $\beta_C=2\pi I_\mathrm{c}R_\mathrm{n}^2C/\Phi_0$ ($C$ is the total junction capacitance), controls the crossover from an overdamped to an underdamped regime and the onset of hysteretic behavior~\cite{finkler_scanning_thesis_2012}. 
However, this model is unlikely to be applicable to nSOTs. 
Specifically, the large wire inductance separating the nanoSQUID tip and the shunt resistor $R_\mathrm{s}$~\cite{steinbach_direct_2001} means that the SQUID is always effectively current-biased at the Josephson frequency where its $I$--$V$ characteristic is determined. 
Negative differential resistance is \emph{not} a feature of a current-biased SQUID within the RCSJ model, implying a different origin for the observed transport characteristic. 
To address this question, we perform time-resolved measurements at a fixed applied flux of $\Phi=0.25\Phi_0$. 
In this scheme, we trace $I_\mathrm{t}(t)$ over a window of $\sim\qty{80}{\us}$ as $I_\mathrm{in}$ is stepped from an initial value of $I_\mathrm{in}(t<0)=\qty{98}{\uA}$, deep in the current state, to a higher target value (Fig.~\ref{fig:fig4}(c)). 
For a target value of $I_\mathrm{in}(t>0)=\qty{110}{\uA}$, which is still within the current state, $I_\mathrm{t}$ rises from \qty{98}{\uA} to \qty{109}{\uA} over a few \unit{\us}, consistent with our instrument bandwidth of $\sim\qty{50}{kHz}$. 
In contrast, for $I_\mathrm{in}(t>0)=\qty{118}{\uA}$ and \qty{127}{\uA}---both of which are in the voltage state---$I_\mathrm{t}$ first rises to a \emph{transient} maximum value before relaxing to a \emph{lower} final value over a $\gtrsim\qty{10}{\us}$ time scale. 
This observation is consistent with a SQUID response dominated by self-heating. 
When the SQUID is biased to the (dissipative) voltage state, the tip temperature rises, lowering the critical current and thus the tip current until the dissipation is balanced by the cooling power of the phonon bath. 
This effect is expected to be more significant in nSOTs than in planar SQUIDs both because thermal dissipation is concentrated in a nanoscale volume and because the quartz substrate is a poor thermal conductor. 

To understand the impact of self-heating on the SQUID response, we compare the transient and steady state behavior in Fig.~\ref{fig:fig4}(d,e). 
Here, the steady state response at a fixed cryostat temperature of \qty{1.59}{K} is overlaid on the transient response $I_\mathrm{t}(t=\qty{7.5}{\us})$ measured for different temperatures. 
The steady-state curve $I_\mathrm{t}(V_\mathrm{t},t\to\infty)$, plotted in thick black, features a section of pronounced negative slope which is absent in the transient curves. 
This strongly suggests that the negative differential conductance arises from the long-time-scale behavior, and thus from tip heating~\cite{gubankov_properties_1972}. 
Within this picture, comparing the base temperature steady-state curve with the transient curves allows us to estimate the effective tip temperature from the intersection of the former with the fixed temperature contour provided by the transients. 
Evidently, the tip heats by as much as \qty{250}{mK} under typical operating conditions. 

Our finding has several implications. 
First, self-heating should induce additional hysteresis even in the overdamped regime of $\beta_C\lesssim1$ due to slow thermal relaxation of the tip. 
This may be responsible for the weakly hysteretic behavior shown in Fig.~\ref{fig:fig4}(a,b) in regimes where no such hysteresis is expected within the RCSJ model. 
Second, thermal relaxation---which is orders of magnitude slower than the Josephson oscillations or other purely electrical processes---can reduce the sensor bandwidth.  
To investigate the true bandwidth of our sensors, we measure the fringe magnetic field generated by an ac current in a micron-scale wire \qty{150}{nm} below our tip. 
Here, the nSOT is placed in high vacuum to minimize parasitic thermal signal generated by ac Joule heating; we thus expect self-heating effects to be even greater than in time-domain measurements where rarefied He gas (0.5--\qty{2}{mbar}) facilitates heat exchange. 
Figure~\ref{fig:fig4}(f) shows the experimentally determined finite-frequency transfer function between SQUID flux generated by the wire and tip current, $\partial I_\mathrm{t}/\partial\Phi$, for several SQUID working points in the negative differential conductance regime. 
We observe pronounced roll-off in the transfer function with a \qty{3}{dB} point of a few kHz, far below the bandwidth of our readout electronics. 
The measured output noise density $S_{I_\mathrm{t}}^{1/2}$ exhibits a similar frequency dependence (Fig.~\ref{fig:fig4}(g)), so that the flux sensitivity is relatively frequency independent (Fig.~\ref{fig:fig4}(h)). 
Notably, the flux noise is also independent of working point, despite large differences in the nominal transfer function, consistent with an intrinsic, input flux noise limited origin. 
In our experience, the larger nSOT flux-to-current transfer function associated with the negative $\partial I_\mathrm{t}/\partial V_\mathrm{t}$ regime (and thus larger signal magnitude) may nevertheless be useful in magnetometry, due to the better signal-to-noise ratio in the presence of additional noise sources higher in the amplification chain. 
However, such improvement is always limited at the intrinsic, frequency-dependent flux noise for any specific sensor. 
Care must also be taken to ensure that the transfer function is calibrated at the measurement frequency, and not assumed to be the same as in the static limit. 

In summary, our improved cryogenic deposition results in a smooth, polycrystalline In film, with which we demonstrate a low, size-independent white noise floor and a significantly reduced quasi-dc $1/f^\alpha$ noise for magnetometry. 
We also find that nSOT sensitivity calibration depends sensitively on tip self-heating, which both induces hysteresis and limits the sensor bandwidth. 
The increasing importance of applying nSOT sensing in the millikelvin regime, where such self-heating may be severely limiting, motivates the development of nSOT readout techniques which do not rely on the dissipative voltage state but instead directly measure the modulation of the tip Josephson inductance within the current state~\cite{levenson-falk_dispersive_2016}.

\begin{acknowledgments}
The authors thank E. Zeldov, N. Auerbach and Z. Wang for helpful discussion and K. P. Koirala and A. Genc for technical support. 
A.F.Y. acknowledges primary support for this work by the Department of Energy under award DE-SC0020043 and the Gordon and Betty Moore Foundation's Experimental Physics Investigator award GBMF13801 which provided equal support. 
E.R., O.I.S., and T.B.A. acknowledge direct support by the National Science Foundation through Enabling Quantum Leap: Convergent Accelerated Discovery Foundries for Quantum Materials Science, Engineering and Information (Q-AMASE-i) award number DMR-1906325; the work also made use of shared equipment sponsored under this award. 
\end{acknowledgments}

\section*{References}
%

\end{document}